\documentclass[%
  reprint,
  amsmath,amssymb,
  aps,
  prd,
  superscriptaddress,
]{revtex4-2}

\usepackage{graphicx}
\usepackage{dcolumn}
\usepackage{bm}
\usepackage{hyperref}
\usepackage{booktabs}
\usepackage{multirow}
\usepackage{xcolor}
\colorlet{BLUE}{blue}

\providecommand{\aap}{Astron. Astrophys.}
\providecommand{\aapr}{Astron. Astrophys. Rev.}
\providecommand{\aj}{Astron. J.}
\providecommand{\apj}{Astrophys. J.}
\providecommand{\apjl}{Astrophys. J. Lett.}
\providecommand{\apjs}{Astrophys. J. Suppl.}
\providecommand{\jcap}{JCAP}
\providecommand{\mnras}{Mon. Not. R. Astron. Soc.}
\providecommand{\prd}{Phys. Rev. D}
\providecommand{\prl}{Phys. Rev. Lett.}
\providecommand{\ssr}{Space Sci. Rev.}

\newcommand{\gagg}{g_{a\gamma\gamma}}
\newcommand{\ma}{m_a}
\newcommand{\muev}{\,\mu\mathrm{eV}}
\newcommand{\GeV}{\,\mathrm{GeV}}
\newcommand{\mJy}{\,\mathrm{mJy}}
\newcommand{\GHz}{\,\mathrm{GHz}}
\newcommand{\MHz}{\,\mathrm{MHz}}
\newcommand{\Msun}{M_{\odot}}
\newcommand{\Mpc}{\,\mathrm{Mpc}}
\newcommand{\keV}{\,\mathrm{keV}}
\newcommand{\nbreak}{\nu_{\rm break}}
\newcommand{\DL}{D_{\rm L}}
\newcommand{\Mvir}{M_{\rm vir}}
\newcommand{\fgamma}{f_\gamma}
\newcommand{\sigmaa}{\sigma_a}
\newcommand{\Dnuline}{\Delta\nu_{\rm line}}
\newcommand{\tauax}{\tau_{a}}
\newcommand{\Mdec}{M_{\rm dec}}
\newcommand{\Jdec}{J_{\rm dec}}
\newcommand{\sigmalos}{\sigma_{\rm los}}
\begin{document}

\preprint{APS/123-QED}

\title{Broadband constraints on axion-like particle dark matter from the Coma cluster radio halo and prospects for the SKA}

\author{Ramananda Santra}
\email{ramananda.santra@icts.res.in}
\affiliation{International Centre for Theoretical Sciences, Tata Institute of Fundamental Research, Bangalore 560089, India}

\author{Samik Mitra}
\email{samik.mitra@icts.res.in}
\affiliation{International Centre for Theoretical Sciences, Tata Institute of Fundamental Research, Bangalore 560089, India}

\author{Aniket Nath}
\email{aniket.nath@icts.res.in}
\affiliation{International Centre for Theoretical Sciences, Tata Institute of Fundamental Research, Bangalore 560089, India}

\date{\today}

\begin{abstract}
We present upper limits on the axion-like particle (ALP) photon coupling constant $\gagg$ from a broadband spectral analysis of the Coma cluster (Abell~1656) radio halo. We have used flux density measurements spanning 30.9,MHz to 6.6,GHz, which probe ALP masses from $0.26,\muev$ to $55.9,\muev$, the widest continuous mass coverage from any single cluster to date. We model the synchrotron foreground with the physically motivated in-situ reacceleration spectrum, which provides a substantially better description of the strongly curved Coma halo spectrum than the simple power law adequate for the Bullet cluster. We adopt an aperture-matched profile-likelihood analysis as our primary statistical estimator, fitting the full 23-point radio spectrum simultaneously at each tested axion mass. For the robust CMB-only and CMB+ERB photon baths, the $2\sigma$ upper endpoints at $\ma=55.9,\muev$ are both $\simeq4.35\times10^{-8}\,\GeV^{-1}$. Under the conditional ICM kinetic-temperature prescription for the stimulating photon bath, the corresponding limit strengthens to $\gagg<7.33\times10^{-12}\,\GeV^{-1}$, lying below the CAST helioscope and horizontal-branch stellar bounds at the high-frequency end of the Coma spectrum, while the lowest-frequency bins remain weaker than these stellar-evolution limits. At $\ma>40,\muev$, the conditional ICM-enhanced limits are comparable to the sensitivity reached by the MADMAX prototype, while providing continuous broadband coverage across this mass range. We further forecast the sensitivity achievable with the Square Kilometer Array (SKA) in its high-frequency bands. Under the same conditional ICM photon-bath prescription, an ideal thermal-noise-limited SKA-MID Band~5b observation with 100,h of integration on Coma would reach $\gagg\sim7.5\times10^{-13},\GeV^{-1}$ across $70$--$130,\muev$, extending broadband sensitivity into a mass range that remains sparsely constrained by present experiments. A systematic comparison across 14 galaxy clusters demonstrates that the luminosity distance to the observer is the dominant figure of merit, with the nearby Ophiuchus cluster ($z=0.028$) emerging as the premier SKA-MID target in our forecast analysis, at a projected limit of $\gagg\sim2.70\times10^{-13},\GeV^{-1}$.

\end{abstract}


\maketitle

\section{\label{sec:intro}Introduction}

One of the oldest and most persistent puzzles in the Standard Model of particle physics is the strong CP problem: the Quantum Chromodynamics (QCD) Lagrangian admits a CP-violating term whose coefficient is experimentally constrained to be smaller than $\sim 10^{-10}$, yet nothing in the theory forbids it from being of order unity. Peccei and Quinn proposed a resolution by promoting this coefficient to a dynamical field~\cite{peccei77prl,peccei77prd}, whose oscillations give rise to a light pseudoscalar particle, the axion, independently predicted by \cite{weinberg78, wilczek78prl}. The axion acquires a small mass through QCD instanton effects, and its two-photon interaction vertex is described by the coupling $\gagg$. For the QCD axion, both the mass and the coupling are set by the same Peccei--Quinn symmetry-breaking scale $f_a$, so they are tightly correlated.

Axion-like particles (ALPs) are generalisations of the QCD axion that appear widely in string theory compactifications and other beyond-Standard-Model frameworks~\cite{jaeckel10, svrcek06, arvanitaki10}. For ALPs, the mass $\ma$ and coupling $\gagg$ are independent parameters, and the ALP landscape spans many orders of magnitude in both. Regardless of their theoretical origin, a key feature shared by axions and ALPs is that they behave as cold dark matter in the early universe when produced via the misalignment mechanism~\cite{preskill83,abbott83,dine83}, making them among the most theoretically motivated dark matter candidates.

The axion decays spontaneously into two photons at a rate

\begin{equation}
  \Gamma_a \equiv \tauax^{-1} \propto \gagg^2\,\ma^3,
\end{equation}

but for sub-eV masses this lifetime vastly exceeds the age of the universe,
making direct detection through spontaneous decay impossible in practice.
The situation changes in the presence of a dense photon bath.
Stimulated emission enhances the decay by the photon occupation number $\fgamma$ of the ambient radiation field, so that in environments where $\fgamma \gg 1$ a detectable radio signal can emerge. Chan~\cite{chan21nat} proposed that the hot ICM of a massive galaxy cluster can provide exactly such an enhancement: for a plasma temperature $T \sim \mathrm{few}$\,keV, $\fgamma$ at GHz frequencies can reach $\sim 10^9$, boosting the axion signal into a regime accessible to modern radio telescopes. This ICM-enhanced prescription can be retained as a fiducial stimulated-decay scenario and should be separated from the more conservative CMB-only and CMB+ERB cases. This distinction is important because the stimulated decay rate is controlled by the local photon phase-space density at the decay frequency, not by the gas kinetic temperature alone.

Galaxy clusters are natural laboratories for this search. Their virial
masses of order $10^{15}\,\Msun$ provide large dark matter reservoirs,
while their extended radio halos, the diffuse synchrotron emission from
relativistic electrons spread across Mpc-scale volumes of the
ICM~\cite{feretti12, vanweeren19}, supply the broadband continuum
against which a narrow axion line must be identified. Among all known clusters, the Coma cluster (Abell~1656, $z = 0.0231$) offers favourable conditions for this analysis. Its radio halo is the best-characterised in the sky, with flux density measurements spanning four decades in frequency, from 30.9\, MHz to 6.6\, GHz, accumulated over four decades of observations using single-dish and interferometric techniques~\cite {murgia24}. Recent observations by \citet{murgia24} and \citet{marchegiani26} using Sardinia Radio Telescope (SRT) have added
the two highest-frequency detections at 6.6 and 4.8\, GHz, with careful
Sunyaev--Zel'dovich corrections that are non-negligible at these
frequencies. Compared to the Bullet cluster ($z = 0.296$, $D_L =
1529$\,Mpc) used by \citet{chan21nat}, Coma's proximity ($D_L =
104$\,Mpc) yields a factor of $\sim\!216$ enhancement in predicted
axion flux. More significantly, Coma's broadband spectrum translates
into continuous ALP mass coverage from $\ma \simeq 0.26\,\muev$ to
$56\,\muev$, the widest range from any single cluster, compared
to just $14$--$32\,\muev$ from the single wideband observation of the
Bullet cluster used by \citet{chan21nat}. A further distinction is that
the Coma radio halo spectrum is strongly curved above 1\, GHz, with the local spectral index steepening from $\alpha \simeq 1.1$ at 100\,MHz to
$\alpha \simeq 1.8$ at 10\,GHz~\cite{murgia24}, a signature of continuous electron reacceleration. Searches for ALP signals in galaxy clusters have also been pursued through X-ray spectral irregularities from photon--ALP mixing in cluster magnetic fields~\cite{Wouters2013, Berg2017, Conlon2017}, gamma-ray observations of active galactic nuclei embedded in clusters~\cite{Ajello2016, Adams2025}, and CMB spectral distortions~\cite{Mukherjee19}. The radio halo method explored here is complementary to these approaches: it is sensitive to a different mass range ($\ma \sim \mu$eV), relies on stimulated decay rather than oscillation, and is entirely independent of the cluster magnetic field structure.

Direct laboratory searches for ALPs span a wide landscape of techniques using ground-based experiments. Haloscope experiments such as ADMX~\cite{ADMX2021}, CAPP~\cite{CAPP2020},
HAYSTAC~\cite{Jewell2023}, QUAX~\cite{Crescini2020}, and ORGAN~\cite{ORGAN2017} are sensitive to the QCD axion at sub-$\mu$eV to $\sim25\muev$ with extraordinary coupling sensitivity, but their resonant-cavity architecture constrains them to narrow mass windows at any given time. The MADMAX dielectric haloscope~\cite{Caldwell2017} targets the higher mass range 40--400\,$\mu$eV using a broadband approach, but has not yet reached QCD axion sensitivity. The CAST helioscope~\cite{Altenmuller2024} and future IAXO~\cite{Armengaud2014} experiments probe $\gagg$ at all masses
$\ma \lesssim 0.02$\,eV using solar axions. Stellar evolution bounds from horizontal branch (HB) stars in globular clusters~\cite{Ayala2014} and white dwarf cooling~\cite{Isern2010} provide astrophysical constraints in broad mass ranges.

In this paper, we apply the stimulated axion decay framework of
\citet{chan21nat} to the Coma cluster radio halo, using a compilation
of 23 flux density measurements spanning 30.9\, MHz to 6.6\, GHz. We
fit a physically motivated curved synchrotron background and derive
upper limits on $\gagg$ across the ALP mass range $0.26\,\muev \leq
\ma \leq 56\,\muev$. We further present a sensitivity forecast for the Square Kilometre Array Mid-frequency telescope (SKA-MID), showing that observations in Band~5b (8.3--15.4\, GHz) would place the conditional constraints on $\gagg$ in the entirely unexplored window $70\,\muev \lesssim \ma \lesssim 130\,\muev$. The paper is organised as follows. Section~\ref{sec:cluster} introduces the Coma cluster and our radio data compilation. Section~\ref{sec:spectral} describes the synchrotron background models. Section~\ref{sec:axion} develops the axion signal framework. Section~\ref{sec:limits} presents our upper limits on $\gagg$. Section~\ref{sec:ska} forecasts SKA-MID sensitivity and discusses the constraints from more merging clusters. Section~\ref{sec:discuss} addresses astrophysical systematics and competitive context, and Section~\ref{sec:conclude} summarises our conclusions. We adopt a flat $\Lambda$CDM cosmology with $H_0 = 67.8\,\mathrm{km\,s^{-1}\,Mpc^{-1}}$ and $\Omega_m = 0.308$ \cite{Planck2016}.

\section{\label{sec:cluster}The Coma cluster and its radio halo}

\subsection{Cluster properties}

The Coma cluster (Abell~1656, $z = 0.0231$, $\DL = 104\,\Mpc$) is one
of the nearest, most massive, and best-studied galaxy clusters in the
sky~\cite{Struble1999}. It hosts $\sim\!1000$ member galaxies dominated
by two central giant ellipticals, NGC~4874 and NGC~4889, and is
classified as a dynamically disturbed system undergoing an ongoing
merger with the NGC~4839 subgroup~\cite{Burns1994, Neumann2003}. We adopt a virial mass $\Mvir = 1.08\times10^{15}\,\Msun$ from weak
gravitational lensing~\cite{Kubo2007} and an ICM temperature $T =
8.5\,\keV$ from joint Chandra and XMM-Newton spectroscopy~\cite{Arnaud2001}.
The ICM is permeated by a tangled magnetic field with a central strength
of $B_{c} \sim 4.7\,\mu G$, inferred from Faraday rotation measures of
background and embedded radio sources~\cite{Bonafede2010}. 

The ICM temperature also sets the 3D velocity dispersion of the dark
matter,
\begin{equation}
    \sigmaa = \sqrt{\frac{3 k_{B} T}{\mu m_{p}}} = 2035\, \mathrm{km~s^{-1}},
    \label{eq:sigma}
\end{equation}

where $\mu = 0.59$ for a fully ionised hydrogen--helium plasma.
This determines the Doppler width of the axion emission line
(Section~\ref{sec:axion}). Equation~(\ref{eq:sigma}) is the three-dimensional thermal/virial velocity scale. The line-of-sight dispersion relevant for a Gaussian Doppler profile is $\sigmalos=\sigmaa/\sqrt{3}\simeq1175\,\mathrm{km\,s^{-1}}$. In the numerical limits quoted below, we keep the broader convention $\sigma_{\rm eff}=\sigmaa$ in order to make a conservative comparison with previous cluster calculations: replacing it by $\sigmalos$ would reduce $\Dnuline$ by $\sqrt{3}$ and strengthen the coupling limits by only $3^{1/4}\simeq1.32$.

\subsection{Radio observations of Coma}
\label{sec:data}

The Coma radio halo was first resolved by \citet{Willson1970} and has
been studied intensively ever since. It extends over $\sim\!1\,\Mpc$
with a roughly circular morphology of $\sim\!35'$ diameter, making
it the largest and best-characterised radio halo in the
sky~\cite{murgia24}. Its proximity, large angular size, and high
surface brightness have made it the benchmark against which radio halo
models are calibrated.

Our flux density values are adopted from 22 measurements spanning 30.9\ MHz to 6.6\ GHz from LOFAR, WSRT, the Cambridge Low Frequency Synthesis Telescope, Effelsberg, and SRT \citet{murgia24}. We supplement this with the SRT 4.8\, GHz detection of \citet{marchegiani26}, yielding 23 points in total. At 4.8 and 6.6\, GHz, the raw flux densities require correction for the thermal Sunyaev--Zel'dovich effect (SZE): inverse Compton scattering of CMB photons off hot ICM electrons produces a brightness decrement below $\sim\!218\,\GHz$ that partially fills in the synchrotron signal. \citet{murgia24} derive corrections of $+29\,\mJy$ at 6.6\,GHz and $+12\,\mJy$ at 4.8\,GHz from a Planck SZ template; without these, the
high-frequency spectrum appears artificially steep. Following
\citet{murgia24}, we have also added a 10 per cent systematic uncertainty in quadrature to all flux density points to account for cross-calibration offsets between instruments operating across different epochs and resolutions.

Several points in the full compilation require additional scrutiny.
The WSRT measurement at 342\ MHz from \citet{Bonafede2022} gives
$5300\pm100\,\mJy$, inconsistent at $15.8\sigma$ with the
\citet{Venturi1990} WSRT value of $3810\pm30\,\mJy$ at the
essentially identical frequency of 326\,MHz. The most plausible
explanation is a difference in the effective aperture used for flux
integration across the two epochs. We retain the \citet{Venturi1990}
value, which is consistent with the spatial analysis of
\citet{murgia24}. The 151\ MHz measurement of \citet{Cordey1985}
lies $5.3\sigma$ below its spectral neighbours and is excluded on
calibration grounds. At 608\,MHz we adopt the point-source-subtracted
value of $1200\pm300\,\mJy$ from \citet{Giovannini1993}, discarding
the pre-subtraction figure of $2100\,\mJy$. The nine frequency bins used for the axion limit derivation are listed in Table~\ref{tab:data}. Where multiple measurements survive the above quality cuts at the same frequency, we retain the point with the smallest combined uncertainty.

\begin{table}[htbp]
\caption{\label{tab:data}Nine frequency bins used for axion limit derivation are reported. The different columns correspond to: observed frequency $\nu$; flux density $S$ and the total uncertainty $\sigma$ statistical and 10 per cent systematic added in quadrature); corresponding ALP mass from Eq.~(\ref{eq:massfreq}); and reference.}

\begin{ruledtabular}
\begin{tabular}{D{.}{.}{3.4} D{.}{.}{5.0} D{.}{.}{5.0}
                D{.}{.}{3.2} c}
\multicolumn{1}{c}{$\nu$ (GHz)} &
\multicolumn{1}{c}{$S$ (mJy)} &
\multicolumn{1}{c}{$\sigma$ (mJy)} &
\multicolumn{1}{c}{$m_a$ ($\mu$eV)} &
Ref. \\
\hline
0.0309 & 49000 & 11136 & 0.26  & \cite{Henning1989} \\
0.1440 & 12200 &  1221 & 1.22  & \cite{Bonafede2022} \\
0.3260 &  3810 &   382 & 2.76  & \cite{Venturi1990} \\
0.4080 &  2000 &   283 & 3.45  & \cite{Kim1990,Giovannini1993} \\
0.6080 &  1200 &   323 & 5.15  & \cite{Giovannini1993} \\
1.4000 &   640 &    73 & 11.85 & \cite{Deiss1997} \\
2.6750 &   109 &    30 & 22.64 & \cite{Thierbach2003} \\
4.8000 &    61 &    13 & 40.62 & \cite{marchegiani26} \\
6.6000 &    42 &    11 & 55.85 & \cite{murgia24} \\
\end{tabular}
\end{ruledtabular}
\end{table}

\section{\label{sec:spectral} Radio synchrotron background models}

\subsection{Reacceleration of electrons in the ICM}

Radio halos in merging clusters trace the re-energisation of a seed
population of relativistic electrons by turbulence injected during
cluster mergers~\cite{Brunetti2007, Brunetti2014}. As the turbulence decays over a crossing time of $\sim\!1\,$ Gyr, it transfers energy to the electron population through resonant and non-resonant wave--particle interactions, sustaining the synchrotron emission that we observe as the radio halo. The radiating electrons simultaneously lose energy through synchrotron radiation in the ICM magnetic field and inverse-Compton
scattering off CMB photons, with the latter dominating in the weak-field
($B \lesssim B_\mathrm{CMB} \simeq 3.2\,\mu G$ at $z=0$) outskirts. These losses preferentially deplete the high-energy end of
the electron spectrum, producing a spectral steepening above a
characteristic break frequency that evolves with the age of the
electron population. The shape of this break encodes information about their evolution. In the Jaffe--Perola model~\cite{Jaffe1973},
instantaneous isotropisation of the electron pitch angles gives an
exponential cutoff with index 1; in the reacceleration
model of \citet{Thierbach2003}, continuous reacceleration partially
offsets the losses, yielding a softer cutoff with index 0.5, a better match to the observed Coma spectrum. For the axion analysis, the choice of background model matters directly because the residuals between the observed flux and the foreground synchrotron model set the upper limits on any axion contribution at each frequency.

\subsection{Model A: in-situ reacceleration of electrons}\label{model:a}

The primary foreground model we adopt is the in-situ reacceleration
spectrum of \citet{Thierbach2003},
\begin{equation}
  S(\nu) = S_0 \left(\frac{\nu}{\nu_{\mathrm{ref}}}\right)^{-\alpha_0}
           \exp\!\left[-\left(\frac{\nu}{\nbreak}\right)^{0.5}\right],
  \label{eq:insitu}
\end{equation}

where $S_0$ is the flux density normalisation at the reference frequency
$\nu_{ref} = 1\,\GHz$, $\alpha_0$ is the low-frequency injection spectral
index, and $\nbreak$ is the characteristic break frequency above which the
synchrotron and inverse-Compton losses dominate over reacceleration. The exponent 0.5 arises because continuous reacceleration replenishes
the high-energy electron population on a timescale comparable to the
radiative loss time, preventing the sharp spectral cutoff that would
result from a single injection episode.  Fitting equation~(\ref{eq:insitu}) to all the data points, we obtain
$S_0 = 1943\,\mJy$, $\alpha_0 = 1.019$, and $\nbreak = 1.20\,\GHz$,
with a reduced chi-squared of $\chi^{2}_{\nu} = 3.0$. The residual $\chi^{2}_{\nu} > 1$ reflects genuine scatter between instruments rather than model inadequacy: the same 10 per cent systematic floor is insufficient to fully account for all cross-calibration offsets in a compilation spanning four decades. 

\subsection{Model B: log-parabolic spectrum}\label{model:b}

The log-parabolic (or curved power-law) model has become the standard empirical description of steep-spectrum radio sources whose spectral index varies smoothly with frequency~\cite{Massaro2004, Tramacere2007}. This model does not assume a specific loss mechanism or a sharply defined break frequency; instead, it describes the integrated effect of a continuous distribution of electron energies and loss histories across the halo volume, making it a natural choice for sources as spatially complex as the Coma halo. \citet{murgia24} adopt this description for the global Coma spectrum, parameterising it as:

\begin{equation}
  \log_{10}S = \log_{10}S_0
               - \alpha_0\log_{10}\!\left(\frac{\nu}{\nu_{\mathrm{ref}}}\right)
               + k\!\left[\log_{10}\!\left(\frac{\nu}{\nu_{\mathrm{ref}}}\right)\right]^2,
  \label{eq:logpara}
\end{equation}

where $S_0$ is the flux density at reference frequency $\nu_{\mathrm{ref}} = 1\,\GHz$, $\alpha_0$ is the spectral index at $\nu_{\mathrm{ref}}$, and $k < 0$ quantifies the downward curvature: a more negative $k$ corresponds to a more rapidly steepening spectrum. Fitting equation~(\ref{eq:logpara}) to our augmented 23-point compilation with 10 per cent systematic floors, we obtain $S_0 = 748\,\mJy$, $\alpha_0 = 1.504$, and $k = -0.184$, with $\chi^{2}_{\nu} = 3.17$. These values are in close agreement with those of ($S_0 = 743\,\mJy$, $\alpha_0 =1.48$, $k = -0.17$, $\chi^{2}_{\nu} = 4.6$ on their slightly smaller dataset) \citet{murgia24}. The small residual difference in $\chi^{2}_{\nu}$ is attributable to the addition of the \citet{marchegiani26} 4.8\ GHz point, which slightly tightens the constraint on the high-frequency curvature.

\subsection{Model C: simple power law}\label{model:c}

For direct comparison with \citet{chan21nat}, where a simple power law has been taken to model the bullet cluster background as $S(\nu) = S_0\,(\nu/\nu_{\mathrm{ref}})^{-\alpha}$, we have also applied the same functional form to the Coma data, and it leads to $\chi^{2}_{\nu} = 3.7$. The Coma spectrum curves by more than an order of magnitude above any power law shortward of $\sim\!1\,\GHz$, a behaviour that is physically expected given the cluster's dynamical state and the age of the electron population, and that is now unambiguously confirmed by the new SRT measurements. A power-law foreground is therefore not an appropriate model for Coma, and any axion limits derived from it would be systematically biased by the spectral residuals. This also highlights a key qualitative difference between the two clusters: the Bullet cluster lacks the high-frequency coverage and the significant spectral steepening that make curvature so evident in Coma.

\subsection{Model comparison and goodness of fit}

\begin{figure}[htbp]
  \centering
  \includegraphics[width=\columnwidth]{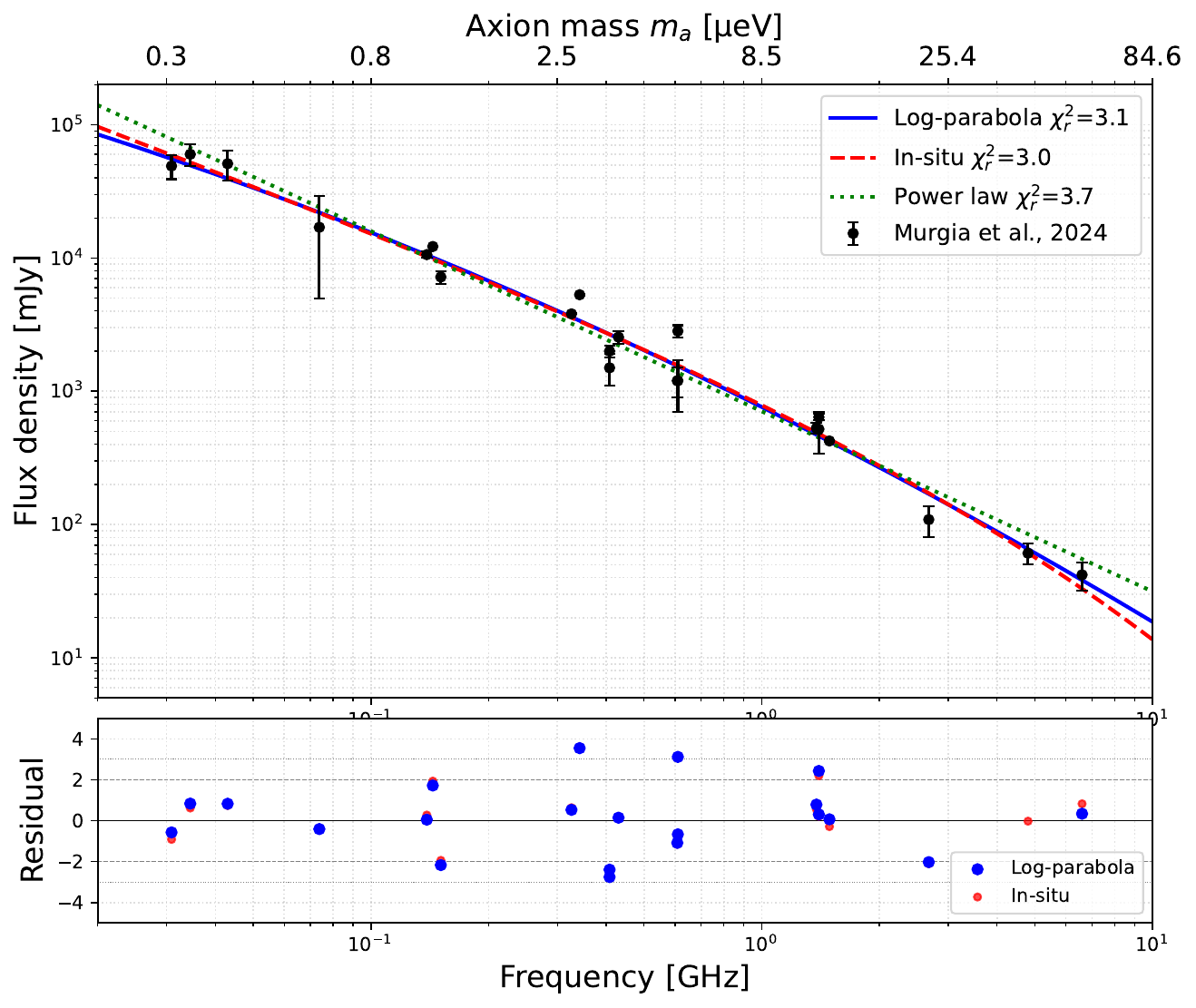}
  \caption{Spectral energy distribution of the Coma cluster radio halo. The
  black circles denote the flux density measurements used in this work,
  compiled from \cite{murgia24, marchegiani26}. Error bars include a 10 per cent systematic uncertainty added in quadrature to the statistical errors. The blue solid line is a log-parabola fit ($\chi^2_\nu = 3.1$);
  red dashed is the Thierbach in-situ reacceleration model ($\chi^2_\nu = 3.0$); and green dotted is the simple power law ($\chi^2_\nu = 3.7$, shown only for reference and clearly rejected). The lower panel shows residuals (data$-$model)/uncertainty for the two curved fits. The secondary axis at the top gives the corresponding ALP mass $m_a = 2h\nu(1+z)/c^2$.}
  \label{fig:spectrum}
\end{figure}

The three models are compared in Fig.~\ref{fig:spectrum} and their
best-fit parameters are reported. Models.~\ref{model:a}, \ref{model:b} both provide an acceptable description of the data, with
$\chi^{2}_{\nu} \approx 3.0$--$3.2$, while the power law is clearly
rejected. The 10 per cent systematic floor added in quadrature
represents a \emph{minimum} cross-calibration uncertainty across the
$\sim\!15$ independent instruments contributing to the compilation
over four decades; the true inter-instrument scatter at some
frequencies exceed this floor, and no simple constant offset can
capture it fully. Moreover, only three data points above 1\, GHz
strongly constrain the spectral curvature, and Models.~\ref{model:a}, \ref{model:b} predict flux densities that agree to within 10 per cent across the full band, smaller than the observed scatter, so they cannot be
statistically distinguished based on $\Delta\chi^{2}$ alone.
We adopt Model~\ref {model:a} (in-situ reacceleration) as our primary foreground for the axion analysis, motivated by its direct physical connection to the continuous turbulent reacceleration inferred from the cluster's merging state. Model~\ref {model:b} is retained as a systematic cross-check: the difference in the axion limits derived under the two foregrounds provides a conservative estimate of the spectral modelling uncertainty, and we report both sets of limits in the next Sections.

\section{\label{sec:axion}Axion signal framework}

\subsection{Mass--frequency relation and line properties}

An ALP of rest energy $\ma c^2$ decays into two photons, each carrying
half the rest energy. Redshifting from the cluster frame to the
observer, the correspondence between ALP mass and observed radio
frequency is

\begin{equation}
  \ma c^2 = 2h\nu_{\rm obs}(1+z),
  \label{eq:massfreq}
\end{equation}

so that the frequency range studied in this paper, spanning 30.9\, MHz to 6.6\, GHz, probes the mass range $0.26\,\muev \leq \ma \leq 55.9\,\muev$.

The emission line has a finite width set by the spread in axion momenta within the cluster gravitational potential. For an isotropic virialised halo, the Gaussian line profile is formally controlled by the one-dimensional velocity dispersion $\sigmalos=\sigmaa/\sqrt{3}$. We nevertheless define an effective velocity width $\sigma_{\rm eff}$ and use $\sigma_{\rm eff}=\sigmaa$ for the numerical tables, which is conservative because it broadens the line and weakens the inferred coupling limit. The Doppler-broadened line width at observed frequency $\nu_{\rm obs}$ is

\begin{equation}
  \Dnuline = \nu_{\rm obs}\,\sigma_{\rm eff}/c \approx 18\,\MHz
  \label{eq:linewidth}
\end{equation}

at 2.675 GHz for Coma when $\sigma_{\rm eff}=\sigmaa$. 
This intrinsic width is narrow, approximately 0.7\% of the
central frequency for the conservative three-dimensional velocity convention, and approximately $0.4$\% if $\sigmalos$ is used, and constitutes a genuinely spectral feature rather than a broadband signal. The analysis for the bullet cluster used the observational sub-band width $\Delta\nu_{\rm sub} = 290\,\MHz$ in the equivalent expression, on the argument that the signal is spread across the sub-band \citet{chan21nat}. Using the sub-band width instead underestimates the line contrast, weakening the derived coupling limits by $\sqrt{\Delta\nu_{\rm sub}/\Dnuline} \approx 3.9$ at 2.675\, GHz (ranging from $\sim\!1.7$ at 30.9\, MHz to $\sim\!5.5$ at 6.6\, GHz). Our limits are correspondingly tighter, and we state this convention explicitly so that future work can make a direct comparison.

\subsection{Photon occupation number and the coupling constant}
\label{sec:fgamma}

Stimulated emission enhances the axion decay rate relative to spontaneous decay by the factor $(1 + 2\fgamma)$, where $\fgamma$ is the occupation number of the ambient photon field at the emission frequency. In thermal equilibrium at temperature $T$,

\begin{equation}
  \fgamma = \frac{1}{e^{x}-1},\qquad
  x = \frac{\ma c^2}{2 k_{B} T},
  \label{eq:fgamma}
\end{equation}

where $\ma c^2$ is the axion rest energy in joules and $x$ is
dimensionless. In the Rayleigh--Jeans limit ($x \ll 1$), this
simplifies to $\fgamma \approx k_{B} T / (h\nu) \gg 1$, which is the
regime relevant for all cases considered here. The enhancement is large
whenever the photon bath is much hotter than the equivalent photon
temperature $h\nu/k_{B}$ at the radio frequencies of interest.

We consider three progressively stronger assumptions for the photon
bath, corresponding to increasing contributions to $\fgamma$.

\textbf{Case~1 (CMB only).} The cosmic microwave background provides a
blackbody spectrum at $T_{\rm CMB} = 2.725(1+z)\,\mathrm{K}$, giving
$\fgamma \approx 20$ at 2.675\,GHz. Although the CMB is the most
robust and universal contribution, it is also the weakest at GHz
frequencies, and limits derived under this assumption are the most
conservative.

\textbf{Case~2 (CMB + extragalactic radio background).} The ARCADE~2
experiment~\cite{Fixsen2011} detected an isotropic radio excess above
the CMB, well-described by an effective temperature $T_{\rm ERB} =
1.19(\nu/\GHz)^{-2.62}\,\mathrm{K}$. Adding this extragalactic radio
background (ERB) raises $\fgamma$ to $\approx 21$ at 2.675\,GHz, a
modest increment at GHz frequencies, though the ERB becomes more
significant at the lower frequencies ($< 500$ MHz) probed by our 30.9\, MHz and
144\,MHz bins where $T_{\rm ERB}$ is large.

\textbf{Case~3 (CMB + ERB + ICM).} Following \citet{chan21nat}, we retain as a conditional benchmark the prescription in which the ICM kinetic temperature sets a dominant Rayleigh--Jeans photon occupation. For a plasma at $T = 8.5\,\keV$, this prescription gives

\begin{equation}
  \fgamma^{\rm ICM} \approx \frac{k_{\rm B} T}{h\nu}
                    \approx 7.5\times10^8
  \quad\text{at }2.675\,\GHz,
  \label{eq:fgamma_icm}
\end{equation}

exceeding the CMB contribution by seven orders of magnitude and
dominating $\fgamma$ entirely. The ratio
$\fgamma(\mathrm{Coma})/\fgamma(\mathrm{Bullet}) \approx 0.47$ is
consistent with the temperature ratio $T_{\rm Coma}/T_{\rm Bullet} =
8.5/17.4 = 0.49$, confirming that the ICM enhancement scales as
expected. We therefore do not use Case~3 as a robust model independent constraint: it is retained only as the conditional ICM kinetic-temperature prescription of Ref.~\cite{chan21nat}, whereas Cases~1 and~2 provide the more robust CMB-only and CMB+ERB baseline constraints.

A central caveat is that Eq.~(\ref{eq:fgamma_icm}) assumes that the relevant radio-frequency photon occupation number is the Rayleigh--Jeans occupation associated with the hot ICM. More generally, the stimulated factor should be computed from the local specific intensity,
\begin{equation}
  \fgamma(\nu,\mathbf{x}) =
  \frac{c^2 I_\nu(\mathbf{x})}{2h\nu^3},
\end{equation}
or equivalently from the local brightness temperature. The gas kinetic temperature equals the radiation brightness temperature only in local thermodynamic equilibrium or in an optically thick medium. For an optically thin ICM, the free--free optical depth satisfies schematically $\tau_{\rm ff}\ll1$ at GHz frequencies and the emergent brightness temperature scales as $T_b\simeq T_e\tau_{\rm ff}$ rather than $T_e$. Consequently, the strongest Case~3 limits should be interpreted as model-dependent ICM-enhanced limits following the prescription of Ref.~\cite{chan21nat}, not as conservative constraints that are independent of the cluster radiative-transfer state. 

\subsection{Decay flux normalization and aperture matching}\label{sec:aperture}

The axion decay lifetime in the parametrisation of \citet{chan21nat} is given by

\begin{equation}
  \tauax = 8\times10^{35}\,\mathrm{s}
           \left(\frac{\gagg}{10^{-10}\,\GeV^{-1}}\right)^{\!-2}
           \left(\frac{\ma c^2}{250\,\muev}\right)^{\!-3},
  \label{eq:lifetime}
\end{equation}

and the total stimulated-decay flux density from the cluster is more generally proportional to the dark-matter mass inside the observational aperture,

\begin{align}
  \Mdec(\Delta\Omega)
  &= \int_{V(\Delta\Omega)} dV\,\rho_{\rm DM}(\mathbf{x}), \nonumber\\
  \Jdec(\Delta\Omega)
  &\equiv \int_{\Delta\Omega} d\Omega\int dl\,\rho_{\rm DM}(l,\Omega).
  \label{eq:jdec}
\end{align}
\begin{equation}
  S_{\rm a} = \frac{\Mdec(\Delta\Omega)c^2\,(1 + 2\fgamma)}
  {4\pi \DL^2\,\tauax\,\Dnuline}.
  \label{eq:fluxax}
\end{equation}

The use of $\Mvir$ corresponds to the full-cluster approximation $\Mdec=\Mvir$. If the radio-flux aperture subtends only the measured radio halo, the limits should be rescaled as $\gagg^{\rm upper}\rightarrow \gagg^{\rm upper}(\Mvir/\Mdec)^{1/2}$.
This aperture matching is an important systematic for a final exclusion analysis. To quantify this, we estimate $M_{\rm dec}(<\theta_{\rm halo})$ using an NFW profile \citep{Navarro1996} normalised so that its 3D enclosed mass at $r_{200}$ equals $M_{\rm vir}=1.08\times10^{15}\,M_\odot$, with $r_{200}$ obtained from the $\Delta=200$ critical-density definition at $z=0.0231$ in our adopted flat $\Lambda$CDM cosmology. In the absence of a directly measured Coma concentration, we adopt $c_{200}=3.4$ from the mass--concentration relation, giving
$r_{200}=2.15\,{\rm Mpc}$ and $r_s=0.62\,{\rm Mpc}$. We project this
profile into a cylinder of radius $R_p$ matching the radio halo's
angular extent ($35'$ diameter, Sec.~\ref{sec:data}, corresponding to
$R_p=0.51\,{\rm Mpc}$ at the angular-diameter distance
$D_A=D_L/(1+z)^2=99.4\,{\rm Mpc}$), truncated along the line of sight at
the 3D boundary $r_{200}$. This gives
\begin{equation}
  r_M \equiv \frac{M_{\rm dec}(<\theta_{\rm halo})}{M_{\rm vir}}
  \approx 0.33,
  \label{eq:rM}
\end{equation}
varying between $0.29$ and $0.36$ for $c_{200}\in[2.4,4.5]$, the range
spanned by the typical scatter in mass--concentration relations at this
mass and redshift. The radio aperture therefore encloses only about a third of the cluster's virial dark-matter content. Applying
Eq.~(\ref{eq:rescale-aperture}),
\begin{equation}
  \gagg \rightarrow \gagg \left(\frac{1}{r_M}\right)^{1/2}
  \approx 1.75\,\gagg,
  \label{eq:rescale-aperture}
\end{equation}
i.e. the central aperture correction corresponds to a factor of
$\sim1.75$ in a simple fixed-normalisation rescaling. The dark-matter normalisation is matched to the radio-halo aperture throughout the analysis. The aperture normalisation is therefore incorporated directly into the signal model and profiled together with the remaining nuisance parameters, rather than applied as an a posteriori rescaling of the coupling limits.

Since $S_{\rm a} \propto \gagg^2$, the upper limit on the coupling constant
follows directly from inverting the previous equation~(\ref{eq:fluxax}):

\begin{equation}
  \gagg^{\rm upper} = \gagg^{\rm ref}
    \sqrt{\frac{S_{\rm lim}}{S_{\rm a}(\gagg^{\rm ref})}},
  \label{eq:ginvert}
\end{equation}

where $S_{\rm lim}$ is the maximum axion flux density consistent with
the data at each frequency bin and $\gagg^{\rm ref} = 10^{-10}\,\GeV^{-1}$
is a convenient reference value. Methods~1 and~2 below define transparent per-bin flux-excess limits and are retained as cross-checks. The profile likelihood of Method~3 is the primary statistical result; all three cases are evaluated with the same aperture-matched dark matter normalisation.

\begin{figure*}
  \centering
  \includegraphics[width=\textwidth]{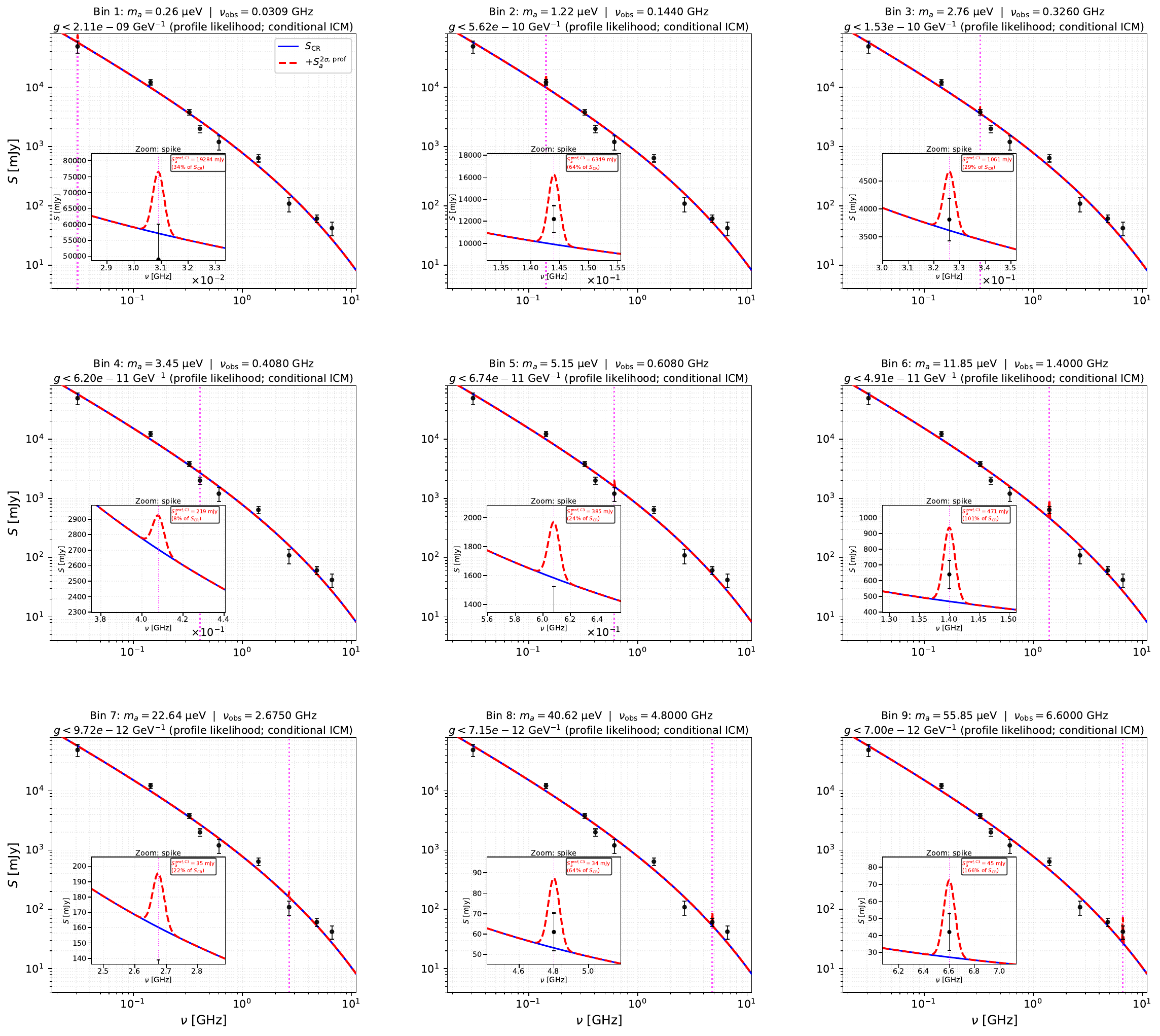}
  \caption{Per-bin spectral visualisation for the nine science frequency bins.
  Each panel shows the nine science measurements (black points), the Thierbach in-situ background $S_{\rm CR}$ (blue solid), and the background plus axion signal with the coupling fixed to the aperture-matched $2\sigma$ Case~3 upper endpoint from the simultaneous 23-point profile likelihood (red dashed). The displayed error bars are the corresponding total uncertainties used in the full spectral likelihood. For visualisation, the red dashed signal shape is evaluated at the central nuisance values; the quoted coupling itself is obtained after profiling the foreground and external nuisance parameters. Case~3 remains the conditional ICM kinetic-temperature benchmark. The inset in each panel resolves the narrow Gaussian axion emission spike within $\pm 12\Dnuline$ of the bin centre frequency; the annotated axion peak flux and its ratio to $S_{\rm CR}$ show the signal normalization corresponding to the profiled upper endpoint.}
  \label{fig:bins}
\end{figure*}

\section{\label{sec:limits}Upper-limit estimation for $\gagg$}

We derive $2\sigma$ upper limits on $\gagg$ using three complementary
methods that bracket the range of assumptions about the axion
contribution to the observed flux density. In the first method
(conservative), we attribute the entire observed flux at each science
bin to a potential axion signal, setting

\begin{equation}
  S_{\rm a} (\rm max) = S_{\rm obs}(\nu_i) + 2\sigma_{\rm tot}(\nu_i).
  \label{eq:method1}
\end{equation}

This is the most pessimistic limit one can place, with no foreground
subtraction performed, and any synchrotron background is implicitly
assumed to be zero. It reproduces the conservative approach of
\citet{chan21nat} and provides an absolute upper envelope on the
coupling constant. In the second method (which is residual based), we
first subtract the best-fit Thierbach synchrotron foreground
$S_{\rm CR}(\nu_i)$ and assign only the positive residual flux to the
axion:

\begin{equation}
\begin{split}
  S_{\rm a} ({\rm max}) ={}& \max\!\bigl[S_{\rm obs}(\nu_i)
  - S_{\rm CR}(\nu_i),\;0\bigr] \\
  &+ 2\sigma_{\rm tot}(\nu_i).
\end{split}
  \label{eq:method2}
\end{equation}

At bins where the observed flux falls below the foreground model
(negative residual), the axion limit is set by the noise floor
$2\sigma_{\rm tot}$ alone. This method is more physically realistic
than the previous one, since the radio halo emission does not vanish
at any frequency and some foreground subtraction is always
appropriate. The foreground parameters are fixed to the global
best-fit values from Section~\ref{sec:spectral} and are not re-fitted
per bin; this avoids over-fitting the background in bins where the
residuals are driven by measurement scatter rather than a genuine
spectral feature. Since $S_{\rm a} \propto \gagg^2$ (from
equations~\ref{eq:lifetime} and \ref{eq:fluxax}), the coupling limit
at each frequency bin follows from a simple rescaling:

\begin{equation}
  \gagg^{\rm upper} = \gagg^{\rm ref}
                      \sqrt{S_{\rm a}(\rm max) / S_{\rm a}(\gagg^{\rm ref})},
  \label{eq:rescale}
\end{equation}

where $\gagg^{\rm ref} = 10^{-10}\,\GeV^{-1}$ is a convenient
reference value and $S_{\rm a}(\gagg^{\rm ref})$ is evaluated from
equation~(\ref{eq:fluxax}) at each bin's central frequency with the
appropriate $\fgamma$ for each case. Both Methods~1 and~2 are applied to all three photon-bath scenarios as cross-checks. Cases~1--2 are the robust photon-bath baselines, and Case~3 is explicitly conditional on the ICM kinetic-temperature occupation prescription.

Methods~1 and~2 are transparent per-bin, flux-excess estimators. In Method~3 we instead construct, at each tested axion mass $m_{a,i}$, a simultaneous likelihood for the full 23-point radio spectrum. The narrow axion contribution is included only for the science measurement at the corresponding frequency $\nu_i$, while all of the radio measurements constrain the synchrotron foreground directly. This avoids using a foreground covariance inferred from the same radio spectrum as an additional prior. The statistic is
\begin{equation}
\begin{split}
\chi_i^2(\gagg,\boldsymbol{\theta}) ={}&
\sum_{j=1}^{23}\frac{1}{\sigma_j^2}
\Bigl[
S_j+\delta_{{\rm SZE},j}
-S_{\rm CR}(\nu_j;\boldsymbol{\theta}_{\rm fg}) \\
&-\mathcal{I}_{ji}
S_a(\nu_i;\gagg,m_{a,i},\boldsymbol{\theta}_{\rm cl})
\Bigr]^2
+\Pi_{\rm ext}(\boldsymbol{\theta}_{\rm cl}) ,
\end{split}
\label{eq:profile_chi2}
\end{equation}
where $\mathcal{I}_{ji}=1$ only for the searched science datum $j=i$ and is zero otherwise. The term $\Pi_{\rm ext}$ contains only constraints that are external to the radio spectrum. Thus each radio datum enters the likelihood once: the 23 measurements jointly determine the foreground parameters, while the searched narrow line is localized to its appropriate science bin. Methods~1 and~2 are therefore best interpreted as
conservative per-bin upper limits for each stated photon-bath
scenario, with the caveat that Case~3 is model-dependent through
Eq.~(\ref{eq:fgamma_icm}).

\subsection{Method 3: profile-likelihood implementation}
\label{sec:method3}

We profile
$\boldsymbol{\theta}=(S_0,\alpha_0,\nu_{\rm break},T_{\rm ICM},
r_M,w_\sigma,\delta_{\rm SZE}^{4.8},\delta_{\rm SZE}^{6.6})$
at every tested mass and coupling. The foreground parameters
$(S_0,\alpha_0,\nu_{\rm break})$ are constrained directly by the
23 radio measurements in Eq.~(\ref{eq:profile_chi2}); no
foreground-covariance prior derived from those same data is used.
The remaining constraint terms are independent of the radio spectral
fit. We adopt $T_{\rm ICM}=8.5\pm1.0\,{\rm keV}$, spanning the
emission- versus volume-weighted range discussed in
Sec.~\ref{sec:systematics}, and the aperture-matched mass normalization
$r_M=0.326\pm0.035$. The central $r_M$ value is the projected NFW mass
fraction for $c_{200}=3.4$, while the quoted width represents half of
the $r_M=0.289$--$0.359$ range generated by $c_{200}=2.4$--$4.5$.
The line-width convention
$w_\sigma\equiv\sigma_{\rm eff}/\sigma_a$ is allowed to vary uniformly
over $[1/\sqrt3,\,1]$, spanning $\sigma_{\rm los}$ to the conservative
$\sigma_{\rm eff}=\sigma_a$ convention. The SZE-correction nuisances
$\delta_{\rm SZE}^{4.8}$ and $\delta_{\rm SZE}^{6.6}$ are Gaussian
constraints with widths equal to 30\% of the Planck-template
corrections of \citet{murgia24}.

At fixed $\gagg$ we minimize the full statistic over
all nuisance parameters. For each mass, let $\widehat{\gagg}_i\geq0$
denote the physical profiled best fit. We define
\begin{equation}
q_i(\gagg)=\chi^2_{i,\rm prof}(\gagg)
-\chi^2_{i,\rm prof}(\widehat{\gagg}_i)
\end{equation}
and quote the upper endpoint satisfying $q_i=4$ as the $2\sigma$
profile-likelihood limit. Referencing the likelihood ratio to the
profiled best fit, rather than fixing the reference to $\gagg=0$,
also treats positive and negative local spectral fluctuations
consistently.

\subsection{Results} \label{sec:results}

We have tabulated the aperture-matched $2\sigma$ Case~3 limits across all nine searched masses (Table~\ref{tab:limits}). Method~3, based on the simultaneous 23-point profile likelihood, is the primary statistical result; Methods~1 and~2 are retained as conservative and two-component residual cross-checks. Figure~\ref{fig:bins} shows the corresponding profile upper endpoint in each science bin as a spectral overlay. At the central nuisance values, the allowed line amplitude ranges from about 8\% of $S_{\rm CR}$ at $\ma=3.45\,\muev$ to about 181\% at $55.9\,\muev$. The residual statistic $\Delta$ in Table~\ref{tab:limits} is retained only as a diagnostic of the local data--foreground agreement; the profile limits themselves are obtained from the simultaneous spectral fit rather than from the residual in a single bin. The largest positive residual among the nine searched measurements is at $1.4\,{\rm GHz}$, $\Delta=+2.35\sigma$, while the $3.45$ and $22.64\,\muev$ measurements lie below the foreground model with $\Delta=-2.49\sigma$ and $-1.70\sigma$, respectively.

\begin{table}[htbp]
\caption{\label{tab:limits} Aperture-matched $2\sigma$ upper endpoints for the conditional Case~3 ICM kinetic-temperature benchmark. $\gagg^{\rm prof}$ is the primary result from the simultaneous 23-point profile likelihood; $\gagg^{\rm cons}$ and $\gagg^{\rm 2c}$ are the conservative and two-component residual cross-checks. $\Delta=(S_{\rm obs}-S_{\rm CR})/\sigma_{\rm tot}$ is shown only as a local diagnostic and uses the same total uncertainty adopted for the corresponding science measurement. Limits are in units of $10^{-11}$ GeV$^{-1}$.}
\begin{ruledtabular}
\begin{tabular}{cccccc}
\multicolumn{1}{c}{$\ma$ ($\muev$)} &
\multicolumn{1}{c}{$\nu_{\rm obs}$ (GHz)} &
\multicolumn{1}{c}{$\Delta$ ($\sigma$)} &
\multicolumn{1}{c}{$\gagg^{\rm cons}$} &
\multicolumn{1}{c}{$\gagg^{\rm 2c}$} &
\multicolumn{1}{c}{$\gagg^{\rm prof}$} \\
\hline
  0.26 &  0.031 & -0.74 & 406.40 & 227.18 & 208.67 \\
  1.22 &  0.144 & +1.88 &  85.33 &  48.58 &  52.96 \\
  2.76 &  0.326 & +0.51 &  31.70 &  14.51 &  15.39 \\
  3.45 &  0.408 & -2.49 &  21.22 &   9.96 &   5.98 \\
  5.15 &  0.608 & -1.19 &  14.75 &   8.72 &   6.66 \\
 11.85 &  1.400 & +2.35 &   6.34 &   4.03 &   4.35 \\
 22.64 &  2.675 & -1.70 &   2.13 &   1.27 &   0.894 \\
 40.62 &  4.800 & +0.62 &   1.13 &   0.700&   0.816 \\
 55.85 &  6.600 & +1.36 &   0.831&   0.628&   0.733 \\
\end{tabular}
\end{ruledtabular}
\end{table}

\subsubsection {The coupling constant from exclusion curve}

\begin{figure*}
  \centering
  \includegraphics[width=\textwidth]{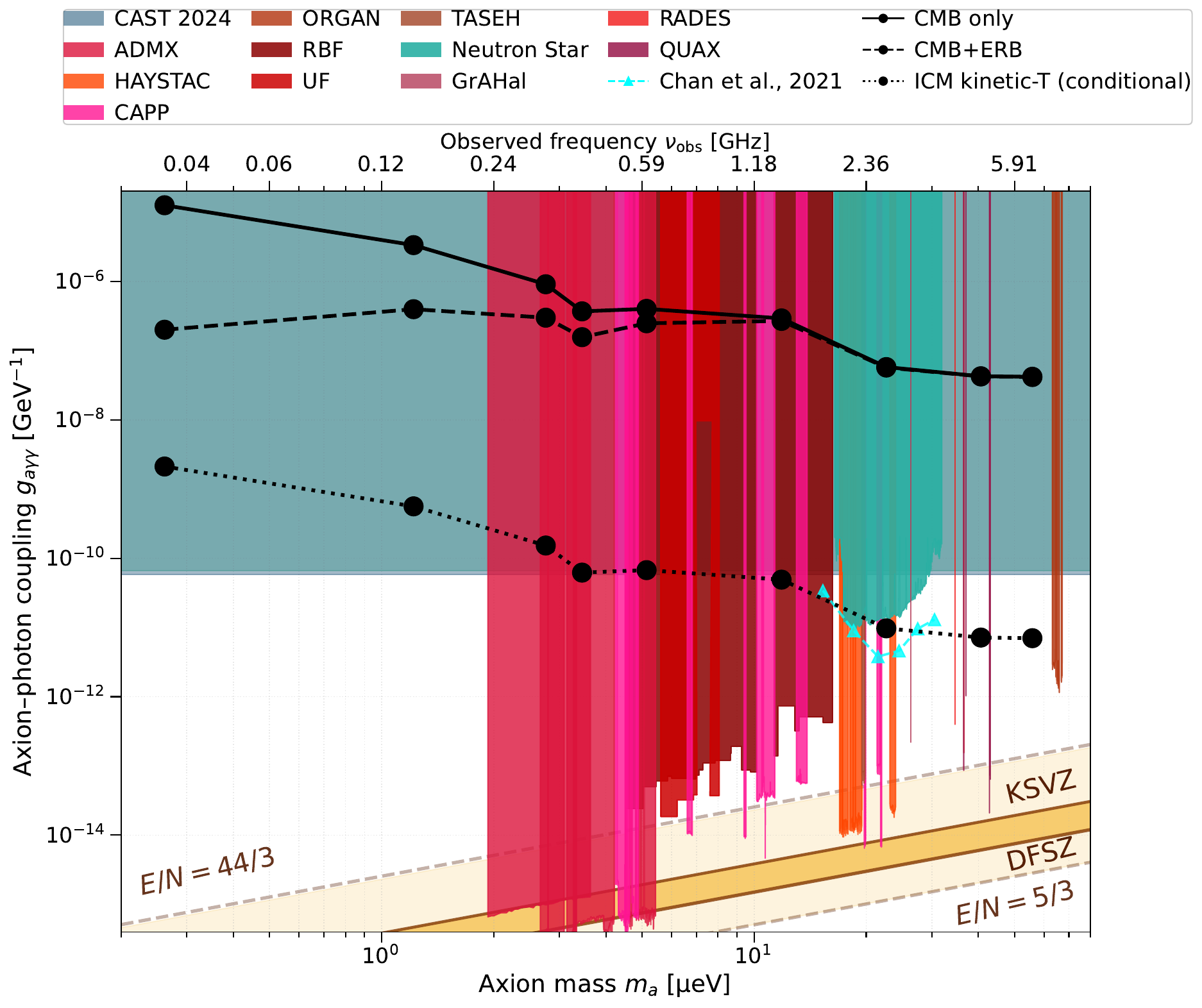}
  \caption{Exclusion plot for the axion-photon coupling $\gagg$ versus axion mass $m_a$. Filled shaded regions: laboratory constraints from haloscope experiments (ADMX~\cite{ADMX2021}, HAYSTAC~\cite{Jewell2023},
  CAPP~\cite{CAPP2020}, ORGAN~\cite{ORGAN2017}, RBF, UF, TASEH, RADES, QUAX, GrAHal) and the CAST 2024 helioscope~\cite{Altenmuller2024}.
  Diagonal band: QCD axion models (KSVZ and DFSZ) from \cite{diCortona2016}, with envelope set by the E/N range $5/3$--$44/3$. The cyan triangles (dashed) are the Bullet cluster limits from Ref.~\cite{chan21nat}. The black solid, dashed, and dotted curves are the revised aperture-matched Coma limits from the simultaneous 23-point profile likelihood for CMB only, CMB+ERB, and the conditional ICM kinetic-temperature prescription, respectively.}
  \label{fig:exclusion}
\end{figure*}

Figure~\ref{fig:exclusion} places our results in the context of the
current experimental landscape for the axion--photon coupling. The different curves show the
aperture-matched limits from the simultaneous 23-point profile likelihood (Method~3) for the CMB-only,
CMB+ERB, and Case~3 photon baths, respectively. For the conditional Case~3 benchmark, at low masses
($\ma \lesssim 3,\muev$), our limits are relatively weak, at the level
of $\gagg \sim 10^{-9}$--$10^{-10},\GeV^{-1}$. This reflects two
compounding effects: the synchrotron foreground is brightest at low
frequencies (the background rises steeply as
$S_{\rm CR} \propto \nu^{-\alpha_0}$, leaving little room for an axion
residual), and the intrinsic decay power is strongly suppressed at low
mass. In the Rayleigh--Jeans ICM prescription
$\fgamma^{\rm ICM} \propto T/(h\nu) \propto \ma^{-1}$, so the occupation
number is actually largest at the lowest masses; however, the stimulated
decay flux scales as $S_a\propto \ma^3\fgamma\propto \ma^2$ in this
limit, and the $\ma^3$ lifetime scaling dominates the low-mass behaviour.
In this regime, the conditional Case~3 Coma limits lie well above the QCD axion band and are far exceeded in sensitivity by the ADMX haloscope~\cite{ADMX2021}, which reaches
$\gagg \sim 10^{-15},\GeV^{-1}$ over the narrow window
$1.9$--$4.2,\muev$.

Toward higher masses, the conditional Case~3 profile-likelihood limits generally become more constraining, although the progression is not strictly monotonic between individual bins. By $\ma = 11.85,\muev$ we reach
$\gagg < 4.35\times10^{-11},\GeV^{-1}$, below the bound provided by
\cite{Altenmuller2024} of $5.8\times10^{-11},\GeV^{-1}$ and the
horizontal-branch stellar limit~\cite{Ayala2014} of
$6.6\times10^{-11},\GeV^{-1}$. The comparison is mass-dependent:
the lower-frequency bins do not uniformly improve upon both
reference limits, whereas the sampled Case~3 profile-likelihood limits
from $\ma=11.85,\muev$ upward lie below both the CAST and HB reference
limits. In the range $10$--$25,\muev$, covered by narrow windows from
CAPP~\cite{CAPP2020} and HAYSTAC~\cite{Jewell2023}, the haloscopes
achieve sensitivities of $\gagg \sim 10^{-13}$--$10^{-14},\GeV^{-1}$,
two to three orders of magnitude below our limits. However, each
haloscope result covers only a few tenths of a $\muev$ in mass at any
given time, whereas our exclusion curve is continuous across
$0.26$--$55.9,\muev$ from a single dataset. These comparisons with the CAST, HB, and haloscope limits refer to the conditional ICM kinetic-temperature benchmark; the CMB-only and
CMB+ERB curves provide the more robust Coma constraints but remain
weaker than these reference limits.

The 1.4\ GHz bin ($\Delta = +2.35\sigma$ with the total uncertainty used in the simultaneous likelihood) remains the largest positive deviation from the Model.~\ref{model:a}, which predicts $\approx 466\,\mJy$ at this frequency. This tension is a genuine inter-instrumental systematic: as the Effelsberg telescope primary flux scale at the epoch of the observation
is known to differ from the modern telescope like Very Large Array (VLA) flux-density scale by 5--10\% for extended sources, and the statistical uncertainty on this single-dish measurement is unusually small ($\approx 5$ per cent), making it disproportionately influential in the global fit. The 10\% systematic floor reduces the effective pull to an acceptable level. We have verified that excluding this bin entirely shifts the adjacent coupling limits by less than 20\%, confirming that our results are not significantly sensitive to this outlier.

The analysis reveals that the photon-bath prescription is a dominant systematic at all masses, because the ratio between the ICM Rayleigh--Jeans occupation and the CMB occupation is approximately set by $T_{\rm ICM}/T_{\rm CMB}$ and remains enormous at GHz frequencies. The ICM occupation decreases as $\fgamma^{\rm ICM}\propto1/\ma$, but it does not approach unity anywhere in the $\mu$eV mass range considered here. The apparent improvement of the limits toward high mass is instead driven primarily by the stimulated-decay scaling $S_a\propto\ma^3\fgamma\simeq\ma^2$ in the Rayleigh--Jeans limit and by the steeply declining synchrotron foreground. The dependence on
foreground model choice is subdominant: because Models~\ref{model:a} and~\ref{model:b} agree to within 10\% across the full band, the coupling limits derived under each model differ by at most $\sqrt{1.10} \approx 5$ per cent, which is negligible compared to the photon bath uncertainty. We therefore
report limits for Model~A (Thierbach) as our fiducial result and note
that Model~B gives consistent values within this margin.

\section{\label{sec:ska}Predictions from SKA-MID Band~5}

The stimulated axion decay rate scales as $S_{a} \propto \gagg^2\,\ma^3\,\fgamma$. In the Rayleigh--Jeans limit relevant to the ICM-enhanced prescription, $\fgamma^{\rm ICM}\propto T/\nu\propto \ma^{-1}$ rather than increasing with mass. Therefore, at fixed coupling the net stimulated flux scales approximately as $S_a\propto \gagg^2 T\ma^2$ for Case~3. The signal still grows rapidly toward higher masses because the lifetime factor contributes $\ma^3$, but this is partly offset by the declining occupation number. Therefore, all SKA projections in this section are explicitly conditional Case~3 benchmarks rather than robust CMB/CMB+ERB forecasts, and the Coma decay mass is aperture-matched with $r_M=0.326$. This scaling makes the high-frequency SKA-MID bands uniquely powerful for testing this benchmark at higher masses, and it motivates examining what sensitivity could be achieved with a dedicated Coma observation in Band 5 of the Square Kilometer Array.

\subsection{Array configuration and sensitivity estimates}

SKA-MID in Phase~1 will comprise 133 SKA1-MID dishes (diameter $D = 15\,\mathrm{m}$) and 64 MeerKAT dishes ($D = 13.5\,\mathrm{m}$) with a maximum baseline of $D_{\rm max} = 150\,\mathrm{km}$~\cite{Braun2019}. For Bands~5a (4.6--8.5\,GHz) and~5b (8.3--15.4\,GHz), the MeerKAT dishes are not initially equipped with high-frequency receivers, so only the 133 SKA1-MID dishes contribute. The array-averaged System Equivalent Flux Density (SEFD) for the 133-dish sub-array is:

\begin{equation}
  \mathrm{SEFD}_{\rm array}
    = \frac{\mathrm{SEFD}_{\rm SKA1}}{\sqrt{n_{\rm SKA}(n_{\rm SKA}-1)}}
  \label{eq:sefd}
\end{equation}

where $n_{\rm SKA} = 133$ and the single-dish SEFDs are taken from Table~1 of \citet{Braun2019}: $\mathrm{SEFD}_{\rm SKA1} = 5.5\, \rm Jy$ in Band~5a and $7.0\, \rm Jy$ in Band~5b. This gives array SEFDs of $\approx 0.0415\, \rm Jy$ and $0.0528\,\rm Jy$, respectively.

The Coma radio halo subtends $\approx 35'$ in diameter, so any SKA-MID observation at these frequencies will resolve it into many independent synthesised beams \cite{murgia24}. The sensitivity to the total integrated flux is an important quantity directly relevant to the axion search, since the signal arises from
dark matter distributed throughout the cluster volume, therefore, must account
for this extended morphology of the synchrotron radio emission. The noise per beam over the physical axion line width $\Dnuline = \nu\,\sigmaa/c$ is:

\begin{equation}
  \sigma_{\rm beam}
    = \frac{\mathrm{SEFD}_{\rm array}}{\eta\sqrt{2\,\Dnuline\,t_{\rm int}}},
  \label{eq:sigbeam}
\end{equation}

where $\eta = 0.9$ is the correlator efficiency and $t_{\rm int}$ is the integration time. The total flux density noise, summed over the $N_{\rm beams} = \Omega_{\rm halo}/\Omega_{\rm beam}$ independent resolution elements covering the halo are:

\begin{equation}
  \sigma_{\rm total} = \sigma_{\rm beam}\sqrt{N_{\rm beams}},
  \label{eq:sigtot}
\end{equation}
with $\Omega_{\rm beam} = (\lambda/D_{\rm max})^2$ evaluated at the
band centre. The $\sqrt{N_{\rm beams}}$ factor represents the
averaging of independent noise realisations across the halo face; it
is the key penalty incurred when searching for an extended signal with
a high-resolution interferometer, and it increases as $\nu^2$ for
fixed $D_{\rm max}$ and fixed halo size. The minimum detectable axion
flux at $2\sigma$ is $S_{\rm min} = 2\sigma_{\rm total}$, from which
the projected coupling limit follows via equation~(\ref{eq:ginvert}). These projections are thermal-noise benchmarks. A real Band~5 observation of the $\sim35'$ Coma halo will require mosaicking because the primary beam is smaller than the full halo at 8--15\,GHz. The recoverability of diffuse emission will also depend on the maximum recoverable angular scale, tapering, short-baseline coverage, primary-beam correction, bright point-source subtraction, and dynamic-range limitations.

To make this degradation concrete, the SKA1-MID primary-beam FWHM
($1.22\,\lambda/D$ for $D=15\,$m) is $12.8'$ at Band 5a centre and
$7.1'$ at Band 5b centre, compared with the $35'$ Coma halo diameter.
Tiling the halo with $\sim50\%$ pointing overlap requires
$N_{\rm mos}\approx13$ and $\approx42$ independent pointings in Bands
5a and 5b, respectively. Adopting a representative diffuse-flux
recovery fraction $\epsilon=0.7$ (motivated by typical short-spacing
and point-source-subtraction losses for extended low-surface-brightness
sources; we have not measured this fraction for Coma at these
frequencies and treat it as illustrative), the combined degradation
factor $N_{\rm mos}^{1/4}\epsilon^{-1/2}$ is $\approx2.3$ in Band 5a
and $\approx3.0$ in Band 5b. With the revised aperture-matched Coma normalization, the corresponding $100\,$h realistic limits are $g_{a\gamma\gamma}\sim1.7\times10^{-12}\,\GeV^{-1}$ (Band~5a) and $\sim2.3\times10^{-12}\,\GeV^{-1}$ (Band~5b), roughly a factor of $2$--$3$ weaker than the idealised thermal-noise benchmarks of Table~\ref{tab:ska}. For $\epsilon$ in the illustrative range $0.5$--$0.9$, the aperture-matched realistic Band~5b limit varies from about $2.7\times10^{-12}$ to $2.0\times10^{-12}\,\GeV^{-1}$.

\subsection{Projected limits and scientific context}

\begin{figure*}
  \centering
  \includegraphics[width=\textwidth]{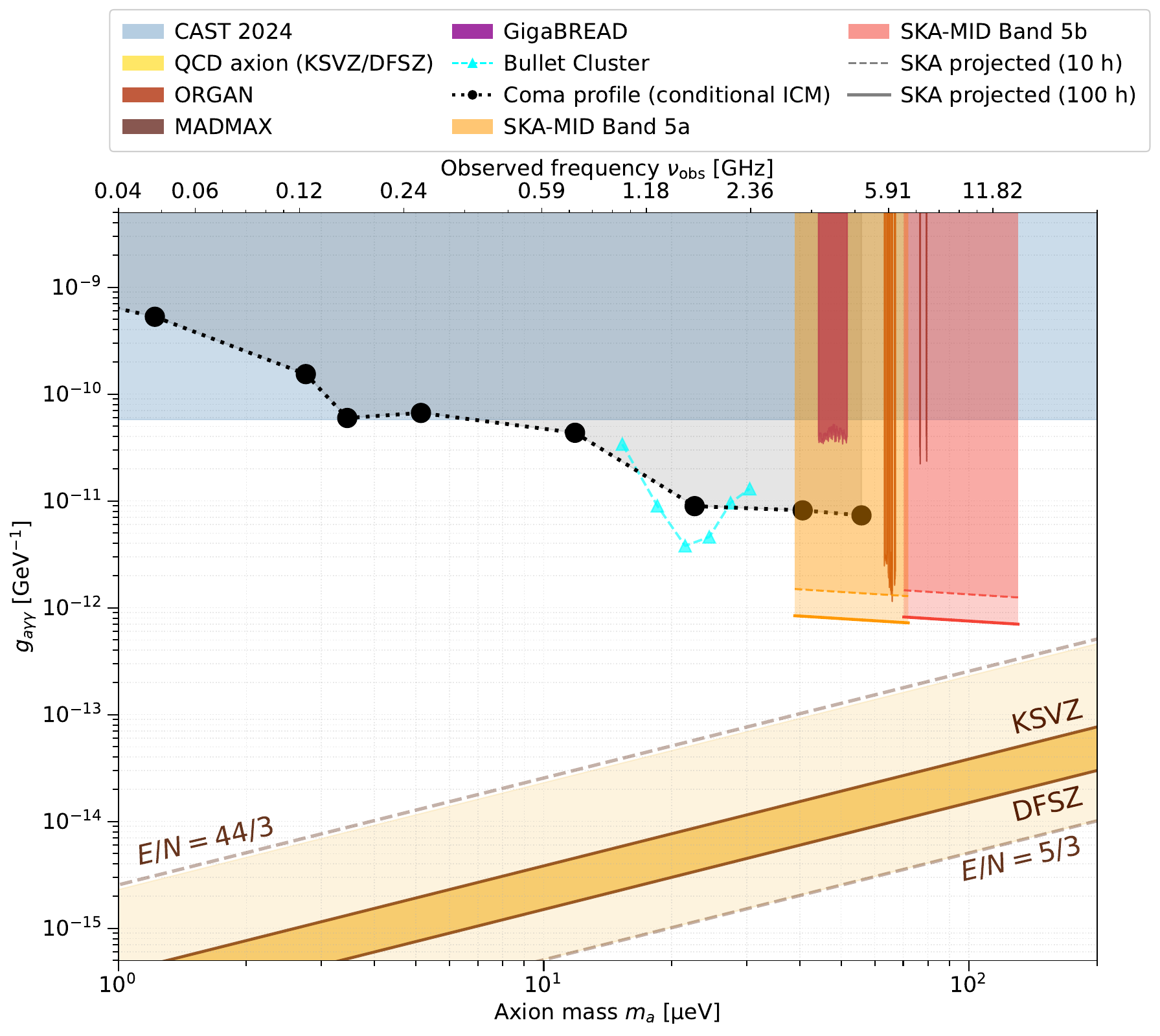}
  \caption{Extended exclusion plot including SKA-MID projections for the Coma cluster. Shaded orange (Band~5a) and salmon (Band~5b) regions mark parameter space accessible with 10\,h (dashed boundary) and 100\,h (solid boundary) observations. The black dotted Coma curve is the aperture-matched Case~3 result from the simultaneous 23-point profile likelihood, and the SKA regions use the same $r_M=0.326$ normalisation. Both the current Case~3 curve and the SKA projections are conditional on the ICM kinetic-temperature photon-occupation prescription, evaluated consistently at $T_{\rm ICM}=8.5\,\keV$. These shaded regions are ideal thermal-noise benchmarks; mosaicking and diffuse-flux recovery degrade the 100\,h limits as quantified in Table~\ref{tab:ska}. Existing constraints, the QCD axion band, and the Bullet cluster result~\cite{chan21nat} are otherwise plotted with the submitted styles.}
  \label{fig:ska}
\end{figure*}

Table~\ref{tab:ska} and Fig.~\ref{fig:ska} present the projected
$2\sigma$ upper limits on $\gagg$ for Bands~5a and~5b at integration times of 10\,h and 100\,h. The limits are evaluated as continuous functions of frequency across each band, yielding the shaded exclusion regions visible in Fig.~\ref{fig:ska}: the dashed boundary marks the 10\,h projection and the solid boundary the 100\,h projection, with Band~5a shown in orange and Band~5b in red.

\begin{table}[t]
\caption{\label{tab:ska} Aperture-matched idealised and realistic projected SKA-MID $2\sigma$ upper limits on $\gagg$ for the Coma cluster under the conditional Case~3 ICM kinetic-temperature benchmark, evaluated at $T_{\rm ICM}=8.5\,\keV$. The central normalization uses $r_M=0.326$; the realistic columns apply $N_{\rm mos}^{1/4}\epsilon^{-1/2}$ with $\epsilon=0.7$ (Sec.~\ref{sec:ska}). Limits in GeV$^{-1}$.}
\begin{ruledtabular}
\begin{tabular}{cccc}
Band & $g^{\rm ideal}_{100{\rm h}}$ & $N_{\rm mos}$ & $g^{\rm real}_{100{\rm h}}$ \\
\hline
5a & $7.6\times10^{-13}$ & 13 & $1.7\times10^{-12}$ \\
5b & $7.5\times10^{-13}$ & 42 & $2.3\times10^{-12}$ \\
\end{tabular}
\end{ruledtabular}
\end{table}

Several aspects of Fig.~\ref{fig:ska} deserve emphasis. First, the projected SKA Band~5a (100,h) limits reach $\gagg \approx 7.6\times10^{-13},\GeV^{-1}$ at $\ma \approx 60,\muev$, a factor of $\sim\!10$ improvement over our current conditional-ICM Coma constraint at 55.9,$\muev$. However, the realistic projected SKA Band~5a (100,h) limit reaches $\gagg\approx1.7\times10^{-12},\GeV^{-1}$ at $\ma\approx60,\muev$, corresponding to an improvement by a factor of $\sim4$ over the current conditional-ICM Coma constraint (idealised: a factor of $\sim10$). This improvement arises from a combination of the larger predicted axion flux at higher mass (the $\ma^3$ scaling) and the substantially lower noise floor achievable with the increase in collecting area relative to the existing SRT data. Second, the Band~5b projection extends the exclusion into the mass range $70$--$130,\muev$, reaching $\gagg \approx 7.5\times10^{-13},\GeV^{-1}$ at 100,h near band centre. This mass range remains comparatively weakly constrained by present searches, particularly outside the narrow resonant windows probed by existing haloscope experiments. The closest competing experiment is MADMAX, whose prototype has demonstrated sensitivity near the lower edge of this range at $\gagg \sim 10^{-11},\GeV^{-1}$~\cite{madmax2026}, several times above the realistic projected SKA Band~5b limit at 100,h and more than an order of magnitude above the idealised benchmark, as visible from the relative positions of the brown MADMAX region and
the red Band~5b boundary in Fig.~\ref{fig:ska}. The GigaBREAD
experiment~\cite{Hoshino2025} also targets this mass range but
has not yet published competitive limits. Third, both SKA bands approach the QCD axion band (KSVZ/DFSZ, shown in gold) to within roughly one to two orders of magnitude in coupling over the upper part of their respective mass ranges.
While reaching the QCD band itself would require an additional substantial improvement in sensitivity, the SKA projections demonstrate that radio observations of nearby clusters can access physically motivated parameter space at $\ma > 50,\muev$ that remains only sparsely covered by current experiments.
The 10,h projections (dashed boundaries in Fig.~\ref{fig:ska}) are already
more constraining than the present conditional-ICM Coma limit in Band~5a, and they exceed all existing broadband constraints above $40,\muev$ in Band~5b. This reflects the steep mass dependence of the signal: at $\ma \sim 100,\muev$, the axion lifetime is shorter by a factor $(100/56)^3 \approx 5.7$ relative to our best current bin, while the Rayleigh--Jeans photon occupation number is smaller by a factor $100/56$. Even a modest investment of telescope time can therefore produce substantially improved constraints in this comparatively unexplored mass range. As for the current Case~3 limits, these SKA forecasts are conditional on the ICM kinetic-temperature prescription for the stimulating photon occupation number.

\begin{figure}[htbp]
  \centering
  \includegraphics[width=\columnwidth]{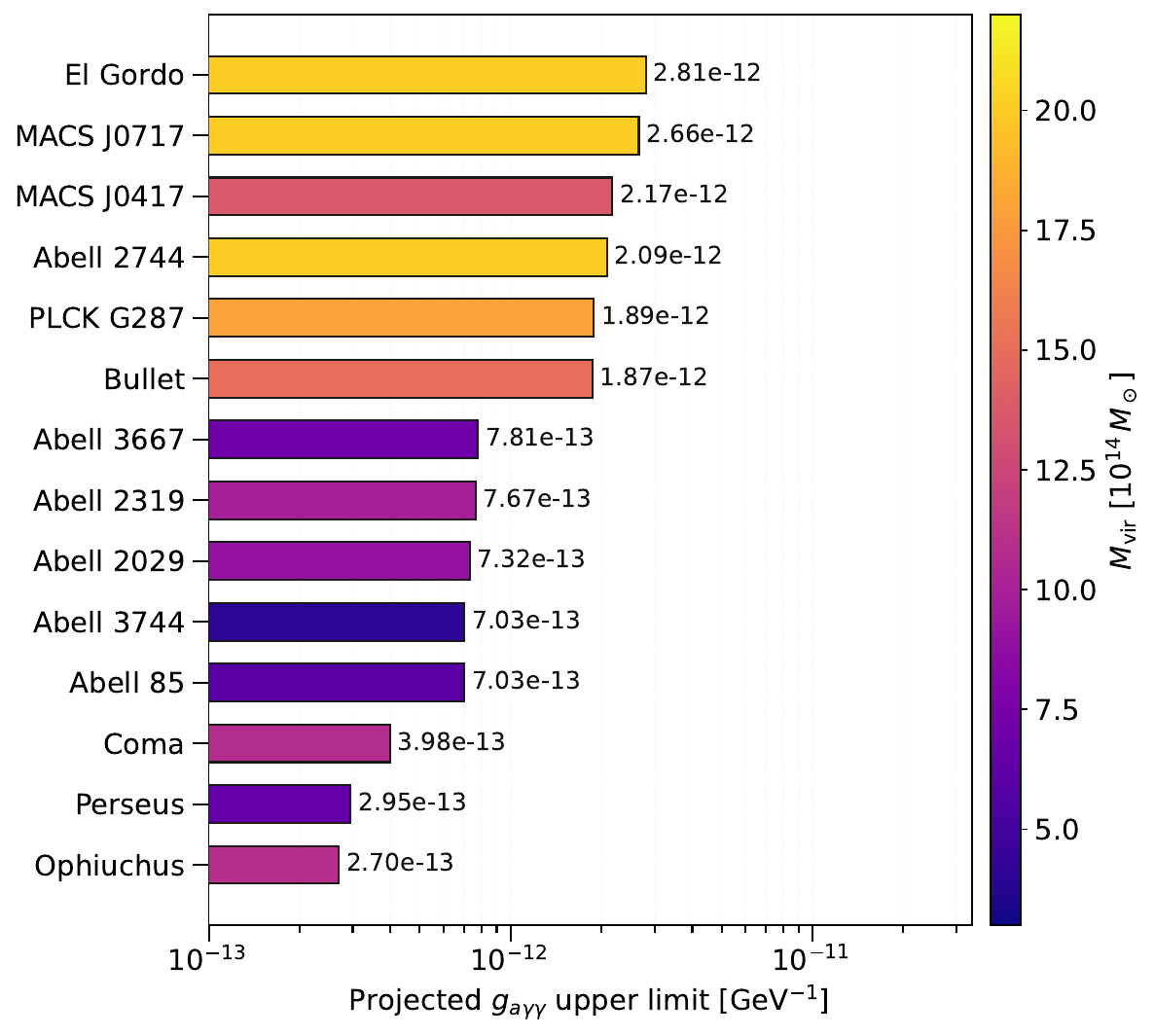}
  \caption{Projected $2\sigma$ upper limits on the axion--photon coupling constant $\gagg$ for 14 galaxy clusters at SKA-MID Band~5b (8.3--15.4\,GHz, $70 \lesssim \ma/\muev \lesssim 130$) assuming 100\,h of integration and the Case~3 photon distribution (CMB + ERB + ICM). This figure illustrates as a homogeneous target-ranking proxy under the conditional ICM kinetic-temperature prescription; it uses virial masses and is not the aperture-matched Coma forecast. Clusters are ranked by sensitivity (strongest limit at left), and the colour bar represents the virial mass of the cluster.}
  \label{fig:multicluster}
\end{figure}

\subsection{Multi-cluster comparison} \label{sec:multicluster}

The predicted axion flux from a cluster scales as $S_{a} \propto
\Mdec\,(1+2\fgamma) / \DL^2$, so the achievable coupling limit scales
as $\gagg \propto \DL(\Mdec\,\fgamma)^{-1/2}$. Therefore, estimation of $\gagg$ incorporates two competing contributions. The aperture-matched dark-matter mass $\Mdec$ favours the most massive clusters, while the distance factor strongly favours nearby systems: halving the distance tightens the coupling limit by a factor of two, whereas doubling the mass or the ICM temperature tightens it by only $\sqrt{2}$. For the 14-cluster ranking in Fig.~\ref{fig:multicluster}, however, the analysis used the same virial-mass proxy for every target rather than cluster-specific radio-aperture decay masses; we retain that homogeneous proxy for ranking only and do not mix the aperture-matched Coma value into an otherwise virial-mass comparison. For the ICM photon bath in Case~3, the temperature dependence enters through $\fgamma^{\rm ICM} \propto T$, providing a further advantage for hot, merging clusters. The optimal target therefore balances luminosity distance, mass, and temperature, with luminosity distance carrying the greatest weight, rather than being simply the most massive cluster available.

To quantify this, we extend the Band~5b 100\,h forecast to a sample
of 14 clusters drawn from the literature, spanning a wide range of
mass, temperature, and redshift. The projected limits are shown in
Fig.~\ref{fig:multicluster}, ranked from strongest (shortest bar,
lowest $\gagg$) to weakest. The colour encodes virial mass, and the
mass alone does not determine the ranking, as several lower-mass nearby clusters can provide better limits than more massive but distant ones. The Ophiuchus cluster ($z = 0.028$, $\Mvir = 1.1\times10^{15}\,\Msun$, $T \approx 9\,\keV$, Dec~$= -23.4^{\circ}$)~\cite{Durret2015} tops the
ranking with a projected limit of $\gagg < 2.70\times10^{-13}\,\GeV^{-1}$ at 100\,h, despite being less massive than the Bullet cluster ($\Mvir = 3.1\times10^{15}\,\Msun$) by a factor of $\sim\!2.8$. Its luminosity distance ($D_L \approx 122\,\Mpc$ vs.\ $1529\,\Mpc$ for Bullet) provides an advantage of $(1529/122)^2 \approx 157$, which the mass disadvantage of $\sqrt{2.8} \approx 1.7$ cannot begin to offset. The Bullet cluster, despite its exceptional mass and high ICM temperature ($T = 17.4\,\keV$, which maximises $\fgamma^{\rm ICM}$), ranks only 6th at $\gagg < 1.87\times10^{-12}\,\GeV^{-1}$, a factor of $\sim\!7$ weaker than Ophiuchus, illustrating in the starkest possible terms why the luminosity distance is an important quantity for selecting targets for future searches of axion-photon coupling. Within this unchanged virial-mass ranking proxy, Coma is plotted in third place at $\gagg < 3.98\times10^{-13}\,\GeV^{-1}$, behind Ophiuchus and Perseus. This plotted proxy value is not the revised aperture-matched Coma forecast; the corresponding 100-h ideal Band~5b forecast for Coma is $\simeq7.5\times10^{-13}\,\GeV^{-1}$ in Fig.~\ref{fig:ska}. Perseus ($z = 0.018$, $\Mvir \approx 6.5\times10^{14}\, \Msun$)~\cite{Churazov2003} would rank second at $\gagg < 2.95\times10^{-13}\,\GeV^{-1}$, but its declination
(Dec~$= +41.5^{\circ}$) places it at the edge of the SKA-MID accessible sky range (Dec~$\sim +40^{\circ}$). Within the same homogeneous virial-mass ranking proxy, among confirmed SKA-MID targets, Ophiuchus is therefore the highest-ranked target, followed by Coma, Abell~85 ($z = 0.056$) at $7.03\times10^{-13}\,\GeV^{-1}$, and Abell~3744 at the same level.

The four clusters: Ophiuchus, Coma, Abell~85, and Abell~3744, all have well-measured radio halo spectra and established SZ profiles, making them immediately ready for a deep axion search without additional ancillary data. Several clusters in the upper portion of the full ranking (El Gordo, MACS~J0717, MACS~J0417) are among the most massive known systems and have high ICM temperatures, but their redshifts ($z \gtrsim 0.3$) substantially degrade their distance advantage. For these clusters, the projected limits lie in the range
$2$--$3\times10^{-12}\,\GeV^{-1}$, comparable to or weaker than our
current Coma result. We also note that some clusters in the lower half
of the ranking (Abell~2029, Abell~2319) host radio halos whose flux
density measurements at GHz frequencies remain sparse or have large
systematic uncertainties; the forecasts for these systems should be
treated as indicative rather than precise. Therefore, the main highlight from Fig.~\ref{fig:multicluster} is the target ordering: a strategic survey of the three to four closest massive clusters accessible to SKA-MID (their declination should be such that the \textit{uv-}coverage is maximised) is favoured by this homogeneous proxy. The plotted $\sim3$--$4\times10^{-13}\,\GeV^{-1}$ scale should not be read as an aperture-matched multi-cluster exclusion forecast; obtaining such limits would require a matched decay mass for each cluster radio aperture. Such a programme would provide redundancy against cluster-specific systematic uncertainties in the foreground model. This motivates a multiple galaxy clusters axion programme as a natural complement to the broader SKA-MID science case.

\section{\label{sec:discuss}Discussion}

\subsection{Astrophysical systematics} \label{sec:systematics}

\subsubsection{ICM properties and photon occupation number}

The spectroscopic temperature $T = 8.5\,\keV$ adopted throughout
this work is an emission-weighted average over the X-ray bright ICM
volume. The volume-weighted mean temperature is somewhat lower,
$\langle T\rangle_V \approx 7\,\keV$~\cite{Arnaud2001}, which would
reduce $\fgamma^{\rm ICM}$ by $\sim\!15$ per cent and weaken our
Case~3 limits by $\sim\!8$ per cent. This is well within the
systematic uncertainties of the flux density compilation and is
negligible compared to the factor of $\sim\!10^7$ separating Cases~1 and~3. We also note that the extragalactic radio background
used in Cases~2 and~3 carries its own systematic uncertainty: its
amplitude and spectral index are debated in the
literature~\cite{Seiffert2011, Fornengo2014}, and the true ERB
contribution to $\fgamma$ could be larger or smaller than we assume
by a factor of a few. Since the ERB is subdominant relative to the ICM in the conditional Case~3 prescription, its uncertainty does not materially affect that analysis; the primary robust interpretation is instead supplied by Cases~1 and~2. The ICM photon occupation number also varies with radius: the temperature declines from $\sim\!9\,\keV$ at the centre to $\sim\!4\,\keV$ beyond $\sim\!1\,\Mpc$~\cite{Arnaud2001}, and $\fgamma^{\rm ICM} \propto T$ traces this gradient. For decaying dark matter, the spatial weighting is linear in the dark-matter density, not quadratic as in annihilation searches. A self-consistent radially resolved calculation would therefore weight the axion signal as
\[
S_a \propto \int_{V(\Delta\Omega)} dV\,\rho_{\rm DM}(\mathbf{x})\,
\bigl[1+2\fgamma(\nu,\mathbf{x})\bigr],
\]
using resolved X-ray temperature and emissivity maps, a dark-matter mass model, and an aperture matched to the radio data. This correction is potentially of order unity and should be propagated into the final uncertainty budget.

A key advantage of the stimulated decay method is that the predicted axion signal is independent of the ICM magnetic-field strength, geometry, and power spectrum. Its normalization is instead determined by the dark-matter content, cluster distance, and the stimulating photon occupation number; in the conditional ICM kinetic-temperature prescription considered here, the latter is specified by the ICM temperature. This contrasts sharply with ALP searches based on photon--ALP oscillation in cluster magnetic fields~\cite{Raffelt1988, Berg2017, Libanov2020}, where the assumed magnetic field power spectrum is an important systematic and can shift limits substantially depending on the model. The stimulated decay method therefore avoids one of the principal astrophysical systematics affecting cluster-based ALP searches, a property that should be emphasised when comparing it with oscillation-based constraints.

\subsubsection{Spectral foreground modelling}

A systematic specific to our analysis, and largely absent in the previous Bullet-cluster study of Ref.~\cite{chan21nat}, is the need to model the strong curvature of the Coma radio spectrum. The relevant uncertainty is not whether a simple power law should be used---it is clearly rejected---but how much the derived axion limits vary between acceptable curved synchrotron foreground models. We have quantified this in Section~\ref{sec:results}: replacing the Thierbach in-situ model with the log-parabolic Model~B changes the coupling limits by at most $\sim\!5$ per cent across all bins. The residuals at individual bins, most notably the revised $+2.35\sigma$ excursion at 1.4\,GHz when the same total uncertainty used by the likelihood is applied, reflect genuine inter-instrument systematics of the different telescopes, rather than deficiencies of the foreground model itself. Our similar approach of a 10 per cent systematic floor, following \citet{murgia24}, prevents these localised outliers from dominating the global fit, at
the cost of a residual $\chi^{2}_{\nu} \approx 3$ rather than unity. We emphasise that this elevated $\chi^{2}_{\nu}$ reflects the inhomogeneity of the dataset, not model inadequacy, and that the foreground modelling uncertainty is subdominant in our error budget.

\subsection{Competitive context relative to haloscope searches}

It is important to place our results in their correct position within the landscape of ALP searches, without overstating or understating their significance. At $\ma \lesssim 25\,\muev$, dedicated haloscope experiments have reached coupling sensitivities of $\gagg \sim 10^{-16}$--$10^{-14}\, \GeV^{-1}$, within one to two orders of magnitude of the QCD axion band~\cite{ADMX2021, CAPP2020, Jewell2023}. Our radio limits at these masses lie $\sim\!2$--$3$ orders of magnitude above the haloscope results. This gap is due to the limitation by the brightness of the synchrotron foreground and the achievable photon occupation number, and none of these improves sufficiently at low frequencies to bridge the sensitivity gap. Therefore, the radio observations of galaxy clusters should not be understood as a better probe than the cavity haloscopes at low ALP masses; they address a different experimental regime entirely.

What radio observations uniquely provide is broadband, simultaneous coverage across many decades of ALP mass from a single targeted observation. A single broadband spectrum constrains $\gagg$ at multiple mass points simultaneously without any retuning, whereas a resonant cavity haloscope explores only a narrow mass window ($\Delta\ma/\ma \sim 10^{-6}$--$10^{-4}$) at any given time. This complementarity is particularly valuable in the mass range $\ma >
40,\muev$, where cavity experiments face severe technical challenges, smaller resonant volumes, denser mode spectra, and rapidly degrading power sensitivity with increasing frequency, and where the predicted QCD axion signal strength also falls relative to the photon noise. In this regime, under the conditional ICM kinetic-temperature prescription, our profile-likelihood limits at $\ma = 40$--$56,\muev$, $\gagg\simeq(7.3$--$8.2)\times10^{-12},\GeV^{-1}$, are comparable to the sensitivity reached by the MADMAX prototype~\cite{madmax2026}, while retaining continuous broadband coverage rather than probing a narrow resonant window. Our projected SKA Band~5b limits at $\ma = 70$--$130,\muev$ extend this broadband sensitivity into a mass range that remains sparsely constrained by present experiments and is targeted by only a limited number of forthcoming searches. Our results are therefore best understood in two distinct framings: as potentially competitive constraints on generic ALP dark matter at $\ma>40,\muev$ under the conditional ICM-enhanced photon-bath prescription, where laboratory coverage is comparatively sparse,
and as complementary constraints at lower masses where they
provide continuous broadband coverage that no haloscope survey can
match without scanning through successive resonant frequency settings.

\subsection{The methodological improvements over the previous study}
\label{sec:compare}

Our analysis is based on the improvement of the  Bullet cluster study \citep{chan21nat} in three methodological respects that collectively sharpen the limits substantially.

First, we use a physical axion line width $\Dnuline = \nu\,\sigma_{\rm eff}/c \approx 18$--$45\,\MHz$ rather than the observational sub-band width $\Delta\nu_{\rm sub} = 290\,\MHz$. The physically relevant width should be set by the line-of-sight velocity distribution; our adopted $\sigma_{\rm eff}=\sigmaa$ is therefore a conservative broadened-width convention relative to $\sigmalos=\sigmaa/\sqrt{3}$. The axion emission is genuinely a narrow spectral feature, and conflating it with a broad observational channel underestimates the line contrast. The improvement in our limits from this correction alone ranges from a factor of $\sqrt{290/18} \approx 4.0$ at 2.675\, GHz to $\sqrt{290/45} \approx 2.5$ at 6.6\, GHz. Second, we correct a numerical error in the photon occupation number formula, present in some prior code implementations, in which a spurious factor of $c^2 \approx 9\times10^{16}$ was inserted into the exponent $x = \ma c^2/(2 k_{\rm B} T)$. This error drives $\fgamma$ to zero at all GHz frequencies, producing artificially weak limits. The corrected formula recovers $\fgamma^{\rm ICM} \approx 7.5\times10^8$ at 2.675\, GHz for the Coma ICM, consistent with the temperature scaling from the Bullet cluster value. Third, we model the synchrotron foreground with a physically motivated curved spectrum (Thierbach in-situ model) rather than a power law. For Coma, the power-law fit fails catastrophically ($\chi^{2}_{\nu} = 3.7$), and the bias it would introduce into the residuals, and hence into the axion limits, is substantial. These three improvements together mean that a direct numerical comparison between our derived limits and limits from bullet clusters requires care. After accounting for the methodological differences, the remaining gap ($\sim\!1.9\times$ at $\ma = 22.6\,\muev$) is well explained by the higher mass and higher ICM temperature of the bullet cluster, as discussed in Section~\ref{sec:results}.

\section{\label{sec:conclude}Summary and conclusions}

We have presented a comprehensive analysis of stimulated axion decay in the Coma cluster radio halo, using flux density measurements spanning 30.9\, MHz to 6.6\, GHz, the widest frequency baseline available for any cluster radio halo. Our primary results are as follows:

\begin{enumerate}

\item The Coma radio halo spectrum cannot be described by a simple power law; therefore, we use the physically motivated in-situ reacceleration model and confirm the Coma radio halo spectrum consistency with the log-parabolic description ($\chi^{2}_{\nu} \approx 3.0$--$3.2$ for both curved models). The two curved models agree on the derived axion limits at the 5\%. 

\item Under the conditional ICM-enhanced photon-bath prescription, our upper limit from the aperture-matched simultaneous 23-point profile-likelihood analysis, including the photon-bath contributions from the CMB, ERB, and ICM, is $\gagg < 7.33\times10^{-12},\GeV^{-1} \quad (\ma = 55.9,\muev)$, approximately a factor of $\sim\!8$ below the CAST 2024 helioscope limit. We emphasise, however, that these comparisons apply to the conditional ICM kinetic-temperature prescription; for the more robust CMB-only and CMB+ERB photon baths, the corresponding limits at $\ma=55.9,\muev$ are both $\simeq4.35\times10^{-8},\GeV^{-1}$.

\item  We have corrected a factor of $c^2$ in the photon
occupation number formula and adopt a physical axion line width $\Dnuline = \nu\,\sigma_{\rm eff}/c$ rather than the observational sub-band approach used for the bullet cluster. The numerical limits use the conservative broadened choice $\sigma_{\rm eff}=\sigmaa$; using the line-of-sight dispersion would slightly strengthen the limits. These corrections improve our limits by a factor of $\sim\!4$ relative to the use of the sub-band methodology for the Coma cluster.

\item In an ideal thermal-noise-limited observational forecast, SKA-MID Band~5b (8.3--15.4, GHz) with 100,h of integration on Coma would reach $\gagg \sim 7.5\times 10^{-13},\GeV^{-1}$ across the ALP mass range $70$--$130,\muev$, a window that remains only sparsely constrained by present experiments. Under the conditional ICM kinetic-temperature prescription, this corresponds to a factor of $\sim\!10$ improvement over our current best Coma limit and reaches substantially below the MADMAX prototype sensitivity in this range. Quantitatively, mosaicking and a representative diffuse-flux recovery fraction $\epsilon=0.7$ degrade the idealised Band~5b 100,h limit from $7.5\times10^{-13}$ to $\sim2.3\times10^{-12},\GeV^{-1}$, still a factor of $\sim3$ improvement over our current best conditional-ICM Coma constraint. Also, 10,h of observations already provide substantially improved broadband sensitivity at $\ma>70,\muev$ under the same conditional ICM photon-bath prescription.

\item Among SKA-MID accessible clusters, Ophiuchus ($z = 0.028$) offers the strongest projected Band~5b limit at $\gagg < 2.70\times10^{-13},\GeV^{-1}$, driven by its small luminosity distance rather than its mass. These multicluster values are intended as a homogeneous target-ranking estimate based on the same virial-mass normalization for all systems, rather than aperture-matched forecasts for individual clusters. A targeted survey of Ophiuchus, Coma, and Abell~85 would collectively probe couplings of order $\gagg \sim 3$--$4\times 10^{-13},\GeV^{-1}$ in this ranking framework continuously across $70$--$130,\muev$, providing both improved sensitivity and cross-cluster validation of the foreground model.

\end{enumerate}

The stimulated axion decay method provides broadband, simultaneous mass coverage from a single radio observation of galaxy clusters, with systematic uncertainties that are different from, and in some respects cleaner than, those of magnetic-field-driven photon--ALP oscillation searches because the decay signal is independent of the cluster magnetic-field strength and structure. Its stimulated component does, however, depend on the assumed ambient photon occupation number, which motivates our distinction between the robust CMB-only and CMB+ERB cases and the conditional ICM kinetic-temperature benchmark. It is not a competitor to cavity haloscopes at low ALP masses, where resonant experiments achieve sensitivities orders of magnitude superior to anything achievable with radio telescopes. Its strongest role is as a broadband, complementary probe of generic ALP dark matter in the $\ma \gtrsim 50,\muev$ range, where the haloscope approach faces severe practical barriers and existing laboratory results are sparse. Under the conditional ICM-enhanced prescription, the projected SKA sensitivity further strengthens the reach of this broadband approach at high masses. The combination of existing radio data, the exceptional spectral baseline of galaxy clusters, and the forthcoming sensitivity of SKA-MID places this approach at a unique and timely intersection of observational capability and comparatively sparsely explored parameter space.

\begin{acknowledgments}
We thank the anonymous referee for their constructive comments that have improved the overall clarity and presentation of the paper. R.S., S.M., and A.N. acknowledge the support of the Department of Atomic Energy, Government of India, under project no. RTI4019. We acknowledge the use of the AxionLimits repository (\url{https://github.com/cajohare/AxionLimits}) for ground-based experimental results shown in Figs.~\ref{fig:exclusion} and \ref{fig:ska}. This work made use of \texttt{OverCite} \citep{shariat26}, an in-editor citation tool for \LaTeX. Parts of the code development and debugging were assisted by Claude (Anthropic), used as an AI coding assistant.
\end{acknowledgments}

\bibliography{aapmsamp}
\end{document}